\documentclass[conference]{IEEEtran}
\IEEEoverridecommandlockouts
\usepackage{cite}
\usepackage{amsmath,amssymb,amsfonts}
\usepackage{algorithm}
\usepackage{algorithmic}
\usepackage{graphicx}
\usepackage{booktabs}
\usepackage{xcolor}
\usepackage{url}
\graphicspath{{./}}
\definecolor{revgreen}{rgb}{0,0.5,0} 

\begin{document}

\title{Quantum Machine Learning for Strong Gravitational\\ Lens Finding:
A Study of Image Encodings}

\author{\IEEEauthorblockN{Farida Farsian, Francesco Schillirò}
\IEEEauthorblockA{\textit{OACT, INAF} \\
Via S. Sofia 78, Catania, Italy \\
farida.farsian, francesco.schilliro@inaf.it}
\and
\IEEEauthorblockN{Andrea Bulgarelli}
\IEEEauthorblockA{\textit{OAS, INAF} \\
Via Pietro Gobetti 93/3, Bologna, Italy \\
andrea.bulgarelli@inaf.it }
\and
\IEEEauthorblockN{Carlo Burigana}
\IEEEauthorblockA{\textit{IRA, INAF} \\
Via Pietro Gobetti 101, Bologna, Italy \\
carlo.burigana@inaf.it}\\
\and
\IEEEauthorblockN{Vincenzo Cardone}
\IEEEauthorblockA{\textit{OAR, INAF} \\
Via Frascati 33, Monteporzio Catone, Italy \\
vincenzo.cardone@inaf.it}
\and
\IEEEauthorblockN{Massimo Meneghetti}
\IEEEauthorblockA{\textit{OAS, INAF} \\
Via Pietro Gobetti 93/3, Bologna, Italy \\
massimo.meneghetti@inaf.it}
\and
\IEEEauthorblockN{Giuseppe Murante}
\IEEEauthorblockA{\textit{OATs, INAF} \\
Via Tiepolo 11, Trieste, Italy \\
giuseppe.murante@inaf.it}
\and
\IEEEauthorblockN{Nicolò parmiggiani}
\IEEEauthorblockA{\textit{OAS, INAF} \\
Via Pietro Gobetti 93/3, Bologna, Italy \\
nicolo.parmiggiani@inaf.it}
\and
\IEEEauthorblockN{Alessandro Rizzo}
\IEEEauthorblockA{\textit{OACT, INAF} \\
Via S. Sofia 78, Catania, Italy \\
alessandro.rizzo@inaf.it}
\and
\IEEEauthorblockN{Giuseppe Sarracino}
\IEEEauthorblockA{\textit{OAR, INAF} \\
Via Frascati 33, Monteporzio Catone, Italy \\
giuseppe.sarracino@inaf.it}
\and
\IEEEauthorblockN{Roberto Scaramella, Vincenzo Testa}
\IEEEauthorblockA{\textit{OAR, INAF} \\
Via Frascati 33, Monteporzio Catone, Italy \\
roberto.scaramella, vincenzo.testa@inaf.it}
\and
\IEEEauthorblockN{Tiziana Trombetti}
\IEEEauthorblockA{\textit{IRA, INAF} \\
Via Pietro Gobetti 101, Bologna, Italy \\
tiziana.trombetti@inaf.it}
\and
\IEEEauthorblockN{Fabio Roberto Vitello}
\IEEEauthorblockA{\textit{OACT, INAF} \\
Via S. Sofia 78, Catania, Italy \\
fabio.vitello@inaf.it}}

\maketitle

\begin{abstract}
Quantum machine learning (QML) is frequently proposed for image classification, yet on realistic scientific imagery quantum models rarely match convolutional neural networks (CNNs). This work is, to our knowledge, the first to apply QML to image classification in the field of \emph{strong gravitational lens finding} which is the binary classification of survey cutouts as lens or non-lens dataset. Because the way a classical image is mapped into a quantum state (the \emph{encoding}) is the decisive design choice on near-term hardware, we carry out a systematic study of image encodings for this task. Holding a variational quantum classifier (VQC) fixed, we vary only the encoding across five strategies: amplitude encoding, matrix product state (MPS) encoding, raw-pixel principal-component encoding with data re-uploading, a wavelet encoding with supervised coefficient selection, and a quanvolutional layer with integrated encoding, and compare against classical convolutional neural network (CNN) baselines and a quantum transfer-learning model.
We find that performance is governed not by how \emph{faithfully} an encoding reproduces the image, but by whether it exposes \emph{class-discriminative} structure: high-fidelity reconstructions of the raw pixels classify no better than coarse ones. We introduce a cheap, cross-validated separability probe that ranks encodings without any circuit training and correctly predicts end-to-end behavior;
guided by it, a VQC operating on learned features reaches $92.7\%$ test accuracy, matching a strong Inception CNN ($92.1\%$) with only $240$ trainable quantum parameters. We intend these results, and the public pipeline behind them, as a starting point for quantum lens finding in forthcoming surveys.
\end{abstract}


\section{Introduction}
Strong gravitational lensing---the bending of light from a background source by a
foreground mass---is a cornerstone probe of dark matter, galaxy structure, and
cosmology~\cite{treu2010,schneider2006}. Lenses are rare, however, and finding
them in survey imagery is a needle-in-a-haystack classification problem. The
challenge is about to intensify: wide-field surveys such as
\emph{Euclid}~\cite{laureijs2011} will image billions of galaxies, among which only
$\mathcal{O}(10^5)$ lenses are expected, far beyond what visual inspection can
handle. Convolutional neural networks (CNNs) have become the established tool for
automated lens finding~\cite{jacobs2017,lanusse2018,petrillo2017}, and dedicated
challenges have benchmarked them on simulated survey data~\cite{metcalf2019}. Yet
the discriminative signal---a faint, spatially localized arc or ring superimposed
on a comparatively smooth galaxy and sky background---is subtle, making the task a
stringent test of any feature extractor.

Quantum machine learning (QML) is increasingly explored for vision tasks, in the hope that high-dimensional quantum feature spaces or favorable inductive biases might help, particularly in low-data regimes~\cite{biamonte2017,schuld2019}. Its
application to \emph{astrophysical} imagery, however, is still nascent.
QML has already been applied
to few other astronomical image-classification tasks such as galaxy and star--galaxy
classification~\cite{hassanshahi2023,astroqcnn}, here we present the application of quantum neural networks to strong gravitational lens finding specifically.

A persistent obstacle for any quantum vision model is \emph{state preparation}:
encoding a classical image into a quantum state. Exact amplitude encoding of an
$n$-qubit state requires $\Omega(2^n)$ gates in general~\cite{plesch2011}, and---
more fundamentally---the encoding determines the function class a variational
circuit can represent~\cite{schuld2021effect}. Much recent work therefore targets
\emph{efficient, high-fidelity} encodings~\cite{green2025,lizziobosco2024}, under
the implicit assumption that a more faithful encoding is a better one.

This paper makes the encoding the object of study: we fix a standard variational
quantum classifier (VQC) and vary \emph{only} the encoding across five strategies
(amplitude, MPS, raw-pixel PCA with re-uploading, wavelet with Fisher selection,
and a quanvolutional layer), comparing against two classical CNN baselines and a
quantum transfer-learning model on frozen CNN features.

\textbf{Contributions.}
\begin{itemize}
\item We present an applications of quantum neural
networks to strong gravitational lens finding together with a reproducible pipeline of classical and quantum baselines.
\item We show that, across encodings, VQC accuracy is governed by the encoding's
\emph{class separability}, not by its reconstruction fidelity or the circuit's
expressibility. The same circuit yields $0.64$ on raw-pixel PCA and $0.93$ on CNN
features---a $29$-point swing attributable solely to the encoding.
\item We give a direct demonstration of the fidelity/accuracy decoupling: sweeping
the MPS bond dimension drives encoding fidelity from $0.75$ to $1.0$ while test
accuracy stays flat at $\approx\!0.59$.
\item We introduce a cross-validated \emph{separability probe} as a training-free
predictor of an encoding's usefulness, and use it to rank five encodings; its
ordering matches that of the fully trained classifiers.
\end{itemize}

The $92.7\%$ model is a hybrid: the CNN does the feature extraction and we claim
\emph{no} quantum advantage. Our contribution is diagnostic---showing \emph{where}
quantum image classifiers lose information and how to detect it cheaply.

\section{Related Work}
\textbf{QML in astrophysics.} Quantum and quantum-inspired classifiers have begun
to appear across the physical sciences, most maturely in high-energy
physics~\cite{guan2021} and, architecturally, through quantum convolutional
networks~\cite{cong2019}. Applications to \emph{astronomical imaging} remain few
and early. Examples include a quantum-enhanced support-vector
machine for galaxy classification~\cite{hassanshahi2023} and hybrid quantum--classical CNNs for galaxy and star--galaxy
classification~\cite{astroqcnn}. The closest precedent to ours is the
quanvolutional study of Lizzio Bosco et al.~\cite{lizziobosco2024}, who classify
radio galaxies (the MiraBest dataset). Within the literature we surveyed we found no prior
study applying quantum neural networks to strong gravitational lens finding,
whereas classical deep learning for this task is well
established~\cite{jacobs2017,lanusse2018,petrillo2017,metcalf2019}.

\textbf{Encodings and state preparation.} Beyond amplitude and angle
encoding~\cite{schuld2019}, tensor-network methods prepare structured states with
shallow circuits. Green and Wang~\cite{green2025} use a matrix product
disentangler to encode images as bond-limited MPS with fidelity exceeding
$99\%$ on few qubits. Data re-uploading~\cite{perezsalinas2020} repeatedly injects
classical features between trainable blocks, making even a single qubit a
universal classifier in the limit of depth. Schuld et al.~\cite{schuld2021effect}
formalize how the encoding fixes the Fourier spectrum a VQC can express.

\textbf{Quanvolutional networks.} Henderson et al.~\cite{henderson2020} introduced
non-trainable quantum convolutions (fixed filters, so outputs can be precomputed)
feeding a classical CNN; Lizzio Bosco et al.~\cite{lizziobosco2024} propose an
\emph{integrated} encoding that decouples qubit count from kernel size and report
gains on radio-galaxy (MiraBest) imagery.

\textbf{Transfer learning and trainability.} Mari et al.~\cite{mari2020} classify
frozen deep-network features with a variational circuit (``dressed'' quantum
network). Expressibility correlates with classifier
performance~\cite{sim2019}, while barren plateaus~\cite{mcclean2018} impede deep
circuit training. Our study is orthogonal: we hold the circuit fixed and isolate
the effect of the encoding.

\section{Dataset and Classical Baselines}
\begin{figure*}[t]
\centering
\includegraphics[width=0.90\textwidth]{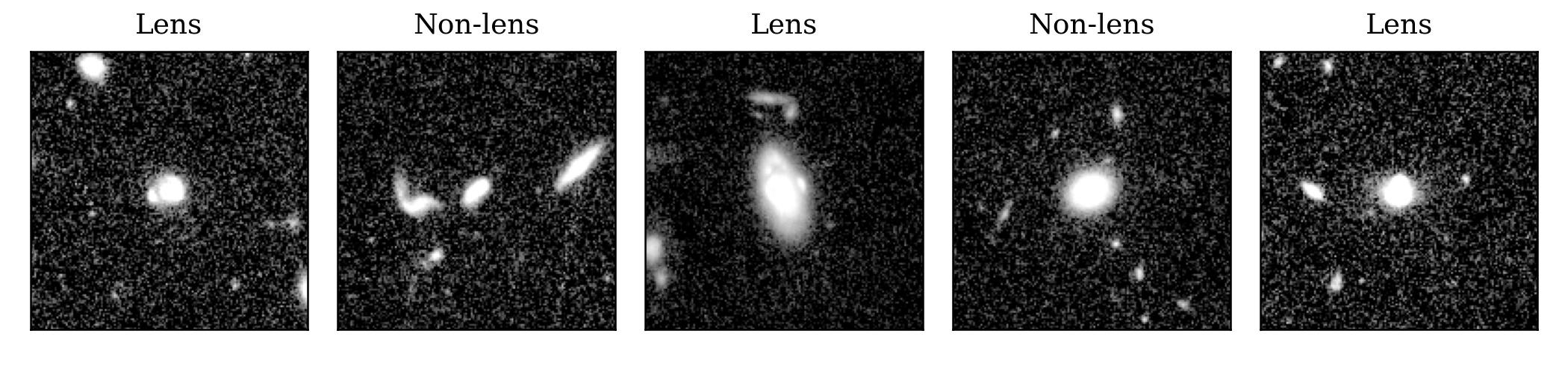}
\caption{Example cutouts from the two classes. The discriminative signal---a
faint lensing arc or ring around the central galaxy---is subtle and spatially
localized; a percentile contrast stretch is applied here for visualization only.}
\label{fig:examples}
\end{figure*}
\textbf{Dataset.} We use a balanced set of $1100$ grayscale strong-lensing
simulation cutouts---$520$ lens and $580$ non-lens images, originally
$150\times150$ pixels (Fig.~\ref{fig:examples}). The cutouts
are simulated galaxy--galaxy strong lenses and matched non-lens galaxies produced
for a strong gravitational lens finding challenge \cite{metcalf2019}. Pixels
are scaled to $[0,1]$ and, where a model benefits from
it, standardized per image. Images are resized per experiment (between
$16\times16$ and $128\times128$) to match each encoding's qubit budget. We adopt a
single fixed, seeded $70/15/15$ split: $770$ training, $165$ validation, and $165$
test images. The validation and test sets are \emph{held constant across every
model}, so all reported accuracies are directly comparable.

\textbf{Classical baselines.} A compact three-block CNN ($\sim\!2.9\times10^5$
parameters) reaches $72.7\%$ test accuracy. As a strong reference we train a
GoogLeNet-style \emph{Inception} CNN ($128{\times}128$ input; four-branch inception
modules with batch normalization; flip/$90^\circ$-rotation augmentation; $L_2$
weight decay and cosine scheduling). It reaches $92.1\%$ test accuracy
($F_1\!=\!0.920$) with $1.8\times10^5$ parameters, our classical upper reference
(Table~\ref{tab:results}).

\section{Quantum Classifier and Encodings}
Algorithm~\ref{alg:workflow} summarizes the complete pipeline common to all models, 
from image preprocessing and encoding, through quantum-circuit training, to final
classification; the per-encoding details follow in the
subsections below.

\begin{algorithm}[t]
\caption{End-to-end workflow: preprocessing, encoding, training,
and classification.}
\label{alg:workflow}
\begin{algorithmic}[1]
\REQUIRE Images $\{(I_k,y_k)\}$ with labels $y_k\!\in\!\{0,1\}$; encoding map
$U_{\mathrm{enc}}$; ansatz $U(\theta)$; epochs $E$
\ENSURE Trained parameters $\theta^\star$ and test predictions
\STATE \textbf{Preprocess:} scale pixels to $[0,1]$, standardize per image, resize
to the encoding's input size
\STATE \textbf{Split:} fixed, seeded $70/15/15$ train/val/test, held constant
across all models
\STATE \textbf{Fixed encoding} (no trainable parameters): map each image to its
representation --- amplitude/MPS amplitudes, PCA or wavelet$+$Fisher features,
precomputed quanvolution maps, or frozen-CNN features (transfer)
\FOR{epoch $=1$ to $E$}
  \FOR{each minibatch $(x,y)$}
    \STATE prepare $|\psi(x)\rangle = U_{\mathrm{enc}}(x)\,|0\rangle^{\otimes n}$
    \STATE apply $U(\theta)$; measure $\langle Z\rangle$ on $2$ qubits $\to$ logits
    \STATE update $\theta$ by Adam on cross-entropy (cosine LR schedule)
  \ENDFOR
  \STATE evaluate on validation; keep best-validation $\theta^\star$
\ENDFOR
\STATE classify the test set with $\theta^\star$; report accuracy and $F_1$
\STATE \textbf{(Diagnostic)} separability probe: $5$-fold CV RBF-SVM on the fixed
encoded features --- no circuit training
\end{algorithmic}
\end{algorithm}

\emph{Notation.} Throughout, $n$ is the number of qubits,
which for the reduced encodings equals the number of input features (PCA components
or selected wavelet coefficients). The symbol $x$ denotes the model input---an
image (amplitude) vector for amplitude/MPS and a feature vector for the reduced
encodings---with $x_i$ or $x_q$ a scalar component. $L$ is the re-uploading depth
(Sec.~\ref{sec:reup}), except in the quanvolution (Sec.~IV-E) where it is a gate
count.

\subsection{Variational quantum classifier}
Unless otherwise noted, the trainable model is a VQC: an encoding stage
$U_{\mathrm{enc}}(x)$ prepares $|\psi(x)\rangle=U_{\mathrm{enc}}(x)|0\rangle^{
\otimes n}$, a trainable ansatz $U(\theta)$ is applied, and two qubits are
measured to produce two class logits,
\begin{equation}
\ell_c(x)=\langle\psi(x)|U^\dagger(\theta)\,Z_c\,U(\theta)|\psi(x)\rangle,
\quad c\in\{0,1\}.
\end{equation}
Here $\ell_c(x)$ is the output logit for class $c$, $x$ the input
image, $|\psi(x)\rangle$ the encoded $n$-qubit state, $U(\theta)$ the trainable
ansatz with parameter vector $\theta$, $U^\dagger(\theta)$ its conjugate
transpose, and $Z_c$ the Pauli-$Z$ operator measured on qubit $c$.
The two logits $(\ell_0,\ell_1)$ are therefore read from
qubits $0$ and $1$ and mapped to class probabilities by a softmax,
$p_c=e^{\ell_c}/(e^{\ell_0}+e^{\ell_1})$, against which the cross-entropy loss is
computed.
For $U(\theta)$ we use either strongly entangling layers (parameterized
single-qubit rotations interleaved with CNOT rings) or, for reduced encodings, a
data re-uploading block (Sec.~\ref{sec:reup}). Only $\theta$ is trained, with a
classical Adam optimizer minimizing cross-entropy under a cosine schedule; we keep
the best-validation checkpoint. By a ``fixed'' encoding we mean that the classical feature map producing the circuit's input (PCA, wavelet
selection, quanvolution, or frozen-CNN features) has no gradient-trained
parameters; the \emph{in-circuit} rotation parameters $\{w,b\}$ of the data
re-uploading encoding (Sec.~\ref{sec:reup}) are trainable and are counted among the
quantum-circuit parameters $\theta$, optimized by the same classical optimizer.
Thus all \emph{learning} still occurs inside the quantum circuit, except for the
transfer-learning model (Sec.~\ref{sec:transfer}), where a pretrained classical
network supplies the features.

\subsection{Amplitude and MPS encoding}
\textbf{Amplitude encoding} loads a normalized $16\times16$ image
$x\in\mathbb{R}^{256}$ as the amplitudes of an $8$-qubit state,
\begin{equation}
|\psi\rangle=\frac{1}{\lVert x\rVert}\sum_{i=0}^{2^n-1} x_i\,|i\rangle .
\end{equation}
Here $x_i$ is the $i$-th (flattened) pixel value, $\lVert x\rVert$
the Euclidean norm used for normalization, $|i\rangle$ the $i$-th computational
basis state, and $n=\log_2(\text{\#pixels})$ the number of qubits ($n=8$ for a
$16\times16$ image).
It is maximally faithful (the whole image is in the state) but, in general,
expensive to prepare.

\textbf{MPS encoding}~\cite{green2025} factorizes the amplitude vector into a
matrix product state,
\begin{equation}
|\psi\rangle=\!\!\sum_{i_1\dots i_n}\! A^{[1]i_1}A^{[2]i_2}\!\cdots A^{[n]i_n}
|i_1\dots i_n\rangle ,
\end{equation}
where each $A^{[k]i_k}$ is a rank-3 core tensor for qubit $k$,
$i_k\!\in\!\{0,1\}$ is the physical (qubit) index, and neighbouring cores are
contracted over virtual (bond) indices of dimension at most $\chi$ (the bond
dimension). Each intermediate core thus has shape
$\chi\!\times\!2\!\times\!\chi$ and the two boundary cores $1\!\times\!2\!\times\!
\chi$ and $\chi\!\times\!2\!\times\!1$. It is computed by sequential SVDs (TT-SVD), truncating each bond to $\chi$---the
optimal fixed-$\chi$ approximation by Eckart--Young. Thus $\chi$ trades fidelity
against preparation depth, interpolating from a coarse ($\chi\!=\!2$) to an exact
($\chi\!=\!2^{n/2}$) encoding; we verified our tensors against PennyLane's
\texttt{MPSPrep} (fidelity $1.0$). We report the fidelity
$F=|\langle\psi|\psi'\rangle|^2$ between the exact image state $|\psi\rangle$ and
its $\chi$-truncated approximation $|\psi'\rangle$ (averaged
over the training set in Table~\ref{tab:mps}).

\subsection{Pixel-PCA with data re-uploading}\label{sec:reup}
To fit raw images into a few qubits, we project the standardized image onto its
top $n$ principal components and encode them with a data re-uploading
classifier~\cite{perezsalinas2020}. Each of $L$ layers re-encodes the features and
applies an entangling block:
\begin{equation}
U(\theta;x)=\prod_{l=1}^{L}\Big[\,W_{\mathrm{ent}}(\theta_l)\!\!
\prod_{q=1}^{n} R_Y\!\big(w_{l,q}\,x_q + b_{l,q}\big)\Big].
\end{equation}
We write $U(\theta;x)$ to make the data dependence explicit,
with $\theta$ including the encoding parameters $\{w_{l,q},b_{l,q}\}$.
Here $L$ is the number of layers, $q$ indexes the $n$ qubits
(one per feature), $x_q$ is the $q$-th principal component, $R_Y(\cdot)$ a
single-qubit $Y$-rotation, $W_{\mathrm{ent}}(\theta_l)$ an entangling block (a ring
of CNOTs with trainable rotations $\theta_l$), and $w_{l,q},b_{l,q}$ are the
trainable per-layer, per-qubit scale and shift; the full parameter set is
$\theta=\{w_{l,q},b_{l,q},\theta_l\}$.
We found the \emph{trainable} encoding $R_Y(w x+b)$ essential: with a bare
$R_Y(x)$ the model is stuck near chance (the circuit cannot rescale features and
sits on a flat landscape), whereas making $\{w,b\}$ trainable rotation-gate
parameters (still optimized only by the classical optimizer) lets the same circuit
learn.

\subsection{Wavelet encoding with supervised selection}
We apply a multi-level $2$D Haar wavelet transform and select the $n$ coefficients
with the largest Fisher discriminant score on the training set,
\begin{equation}
\mathcal{F}_j=\frac{(\mu_{j,1}-\mu_{j,0})^2}{\sigma_{j,0}^2+\sigma_{j,1}^2},
\end{equation}
where $\mathcal{F}_j$ is the Fisher score of wavelet coefficient
$j$, and $\mu_{j,c}$ and $\sigma_{j,c}^2$ are the mean and variance of that
coefficient over the training images of class $c\!\in\!\{0,1\}$ (lens / non-lens).
The index $j$ runs over all coefficients of a $4$-level $2$D
Haar transform, and the $n$ ($=10$ here) highest-scoring coefficients are retained.
We encode the selected coefficients as re-uploading angles. A key observation is
that wavelet-then-PCA is \emph{equivalent} to pixel PCA, because the Haar
transform is orthonormal and PCA is invariant under orthonormal change of basis;
hence any benefit must come from the \emph{supervised} selection of discriminative
detail coefficients, not from the wavelet basis per se.

\subsection{Quanvolutional encoding}
We reimplement the integrated-encoding quanvolution
of~\cite{lizziobosco2024}. A fixed random circuit on $n\!=\!4$ qubits is slid over
$k\times k$ patches ($k\!=\!3$ in our experiments); each of
$L=2k^2$ gates is a two-qubit Pauli rotation whose angle is a patch pixel,
where, for this section only, $n\!=\!4$ is the number of
quanvolution qubits and $L\!=\!2k^2$ is a gate count (not the re-uploading depth
$L$ of Sec.~\ref{sec:reup}). For each gate the two qubits are drawn uniformly
without replacement, and $\sigma_a,\sigma_b$ uniformly from $\{I,X,Y,Z\}$ (excluding
the all-identity pair), following the reference implementation,
\begin{equation}
G(x_i)=\exp\!\big(-\,i\,\alpha(x_i)\,\sigma_a\!\otimes\!\sigma_b\big),
\quad \sigma_a,\sigma_b\in\{I,X,Y,Z\},
\end{equation}
where $G(x_i)$ is the two-qubit gate driven by the $i$-th patch
pixel $x_i$, $i$ (in the exponent) is the imaginary unit, $\sigma_a,\sigma_b$ are
Pauli operators acting on two randomly chosen qubits, $k$ is the kernel side
length, and $\alpha(\cdot)$ maps a pixel to a rotation angle.
With $\alpha(x)=2\beta x\pi$ ($\beta$ a fixed random scalar;
their best ``RndMul'' map), the patch output is the
expected number of qubits measured in $|1\rangle$, $\sum_{q}(1-\langle Z_q\rangle)/2$
(the sum runs over the $n\!=\!4$ qubits), normalized by $k^2$
as in~\cite{lizziobosco2024}; this per-filter constant is
absorbed by the downstream batch normalization and does not affect the decision
boundary; eight such random filters yield eight feature maps that feed
the small CNN. Pixels are quantized to $N$ levels,
$q(x)=\min\!\big(1,\lfloor xN\rfloor/(N-1)\big)$ (the clamp
avoids $q>1$ at $x\!=\!1$; $N$ is the number of levels and $q(x)$ the quantized
pixel), and patch outputs are memoized. We use analytic
expectation values rather than shot sampling, and verified our circuit against the
authors' reference implementation.

\subsection{Quantum transfer learning}\label{sec:transfer}
Finally, we encode the leading principal components of the \emph{frozen} Inception
CNN's penultimate ($216$-d) feature vector as re-uploading angles. The feature
extractor is not trained in this stage; only the quantum circuit is. This is the
``dressed'' quantum network of~\cite{mari2020}, used here to test the ceiling of
the VQC when given high-quality features.

\subsection{The separability probe}\label{sec:probe}
To compare encodings independently of circuit-training noise, we quantify the
\emph{class separability} of each encoded representation with a $5$-fold
cross-validated RBF-kernel SVM (penalty $C\!=\!5$,
$\gamma\!=\!\text{scale}$, standardized features) trained on the (fixed) feature
vectors over all $1100$ images. This estimates how much class information the representation exposes
to a strong, generic classifier, and serves as a cheap predictor of downstream VQC
performance. It costs seconds and requires no quantum-circuit training.

\section{Experimental Setup}
All circuits are simulated noiselessly with PennyLane's \texttt{default.qubit}
device~\cite{bergholm2018} using analytic expectation values and PyTorch autograd;
optimization is as described above (Adam, cosine schedule, best-validation
checkpoint). Because the validation and test sets contain $165$ images each,
single-split accuracies carry a few points of variance, motivating the
cross-validated probe and multi-seed runs where noted. Reported counts are
trainable parameters.
The amplitude and MPS circuits use $8$ qubits, the pixel-PCA
and wavelet re-uploading circuits $10$ qubits, and the transfer circuit $8$ qubits.

\begin{figure}[t]
\centering
\includegraphics[width=0.95\columnwidth]{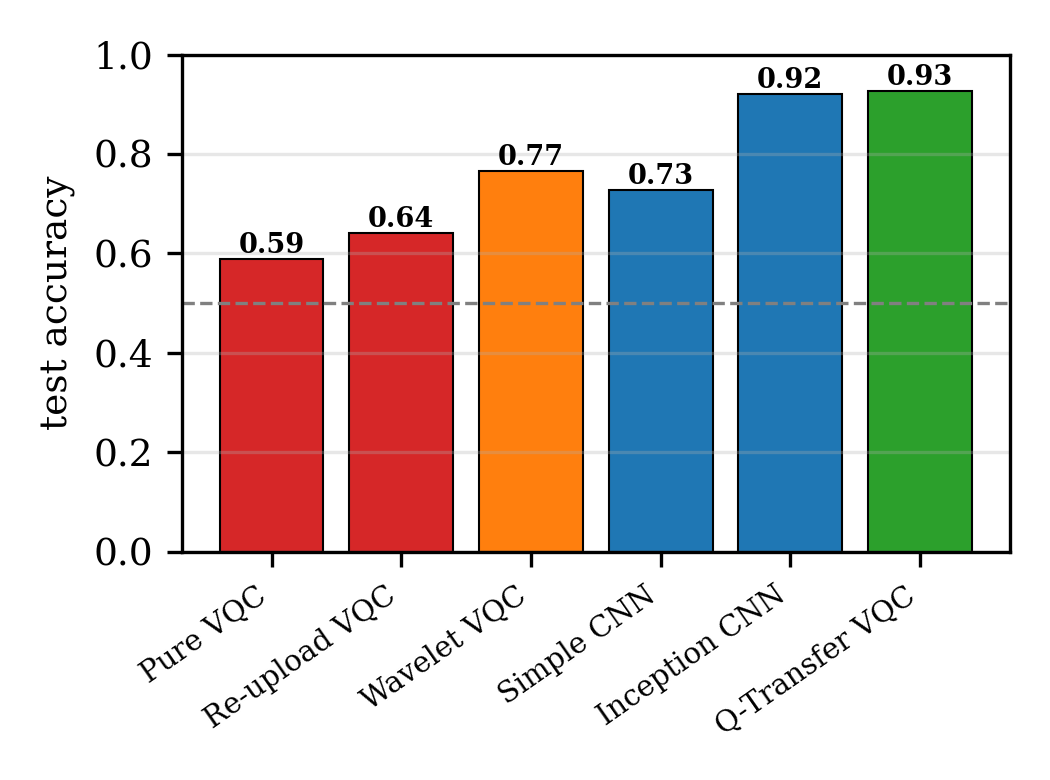}
\caption{Test accuracy of the strong-lens classifiers. Quantum-native models that
encode raw pixels (pure VQC, re-uploading VQC) plateau well below the Inception
CNN; only the wavelet (supervised) encoding and the CNN-feature transfer model
approach or match it.}
\label{fig:models}
\end{figure}

\section{Results}
Table~\ref{tab:results} collects the end-to-end classifiers; Fig.~\ref{fig:models}
visualizes them. We now discuss each encoding in turn.

\begin{table}[t]
\caption{Strong-lens classification (held-out test set, $165$ images).}
\label{tab:results}
\centering
\begin{tabular}{@{}llrrr@{}}
\toprule
Model & Type & Acc. & $F_1$ & Params \\
\midrule
Simple CNN             & classical       & 0.727 & 0.731 & 285{,}634 \\
Inception CNN          & classical       & \textbf{0.921} & \textbf{0.920} & 182{,}578 \\
VQC, amplitude         & quantum-native  & 0.588 & 0.595 & 144 \\
VQC, MPS ($\chi{=}16$) & quantum-native  & 0.588 & 0.575 & 144 \\
VQC, pixel-PCA+reup.   & quantum-native  & 0.642 & 0.629 & 400 \\
Quanv $+$ small CNN    & hybrid          & 0.573$^{\dagger}$ & 0.274$^{\dagger}$ & 7{,}682 \\
VQC, CNN features      & hybrid          & \textbf{0.927} & \textbf{0.926} & 240 \\
\bottomrule
\end{tabular}
\\[2pt]
\footnotesize $^{\dagger}$mean over $5$ seeds; high variance ($\pm0.22$ in $F_1$),
see Sec.~\ref{sec:quanv}.
\end{table}

\subsection{Amplitude encoding}
The pure amplitude-encoded VQC ($8$ qubits, strongly entangling ansatz, $144$
parameters) reaches only $58.8\%$ test accuracy. The entire $16\times16$ image is
present in the quantum state, yet the circuit extracts little class information
from it---a first hint that faithful presence of the data is not sufficient.

\subsection{MPS encoding: fidelity is not accuracy}
\begin{figure}[t]
\centering
\includegraphics[width=0.92\columnwidth]{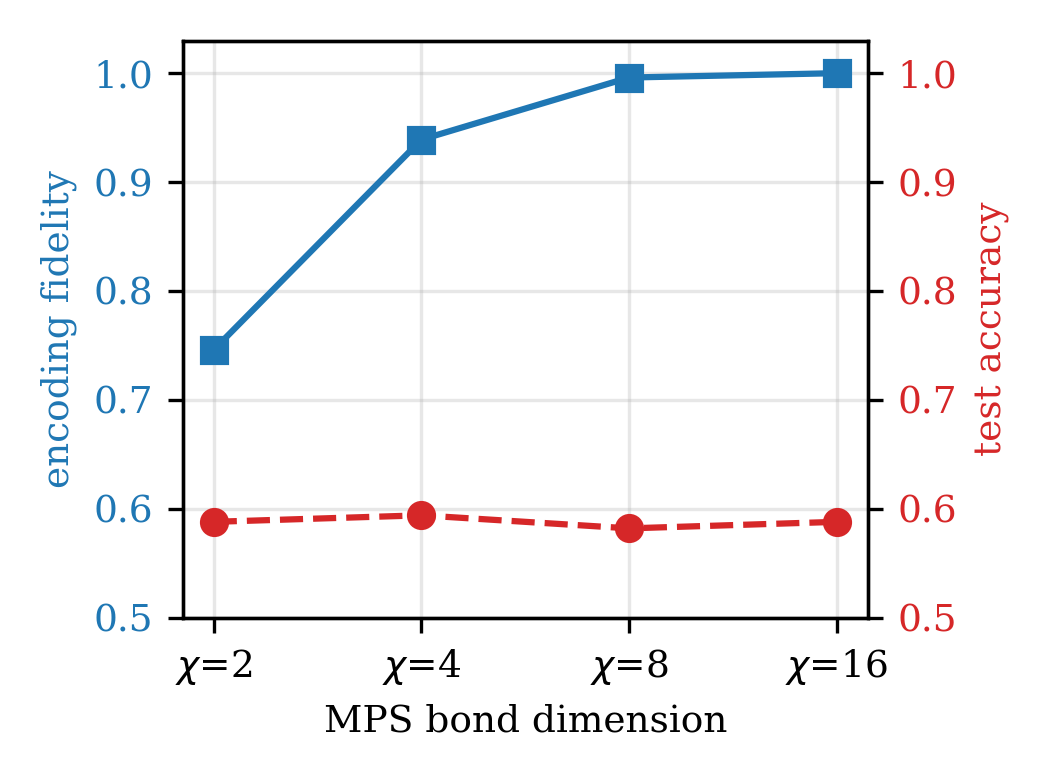}
\caption{MPS encoding. As bond dimension $\chi$ grows, encoding fidelity rises to
$1.0$ while classification accuracy remains $\approx\!0.59$. Reconstruction
fidelity is not predictive of classifier performance.}
\label{fig:mps}
\end{figure}

We sweep the MPS bond dimension $\chi\in\{2,4,8,16\}$ on $8$ qubits
(Table~\ref{tab:mps}, Fig.~\ref{fig:mps}). As expected, encoding fidelity rises
monotonically with $\chi$, from $0.746$ at $\chi{=}2$ to $1.000$ at $\chi{=}16$
(exact amplitude encoding). Strikingly, test accuracy is \emph{flat} at
$\approx\!0.59$ throughout. At $\chi{=}16$ the image is reproduced perfectly, yet
the classifier is no better than the coarse $\chi{=}2$ approximation. Faithfully
placing the raw image into the Hilbert space does nothing for classification: the
class boundary is simply not accessible to the circuit in this representation.

\begin{table}[t]
\caption{MPS bond-dimension sweep ($8$ qubits, $16\times16$ images).}
\label{tab:mps}
\centering
\begin{tabular}{@{}rrrr@{}}
\toprule
Bond dim.\ $\chi$ & Enc.\ fidelity & Best val.\ acc. & Test acc. \\
\midrule
2  & 0.746 & 0.630 & 0.588 \\
4  & 0.939 & 0.679 & 0.594 \\
8  & 0.996 & 0.667 & 0.582 \\
16 (exact) & 1.000 & 0.661 & 0.588 \\
\bottomrule
\end{tabular}
\end{table}

\subsection{Pixel-PCA with data re-uploading}
Reducing the image to $10$ principal components and using a re-uploading circuit
($400$ parameters) gives $64.2\%$ test accuracy---the best of the quantum-native
raw-pixel encodings, but still far from the CNN. The trainable $R_Y(wx+b)$ encoding
was essential (Sec.~\ref{sec:reup}); moreover, $10$ principal components retain only
$\approx\!40\%$ of pixel variance, foreshadowing the ceiling of any raw-pixel
reduction.

\subsection{Wavelet encoding with supervised selection}
Replacing PCA with Haar-wavelet features and \emph{Fisher} coefficient selection
improves matters. Because wavelet-then-PCA equals pixel PCA, we isolate the effect
of supervised selection. Table~\ref{tab:sep} reports cross-validated separability
for a fair, training-free comparison: pixel PCA and wavelet PCA are identical
($0.721$), confirming the orthonormality argument, whereas wavelet$+$Fisher rises
to $0.765$ with notably lower variance. The localized detail coefficients that
Fisher selection retains correspond to the arc structure that global PCA averages
away. (A directly trained wavelet VQC reached validation accuracy $0.79$ but a
noisy single-split test score, reflecting the small test set; the cross-validated
probe is the trustworthy estimate.)

\begin{table}[t]
\caption{Encoding class separability ($5$-fold CV, RBF-SVM, all $1100$ images).}
\label{tab:sep}
\centering
\begin{tabular}{@{}lr@{}}
\toprule
Encoding ($10$ features unless noted) & CV accuracy \\
\midrule
Raw pixels (full)            & $0.699 \pm 0.030$ \\
Pixel PCA                    & $0.721 \pm 0.041$ \\
Wavelet PCA                  & $0.721 \pm 0.040$ \\
Quanvolutional features      & $0.527 \pm 0.021$ \\
Wavelet $+$ Fisher selection & $\mathbf{0.765 \pm 0.019}$ \\
CNN features (PCA, $8$-d)$^{\ast}$ & $\mathbf{0.927}$ \\
\bottomrule
\end{tabular}
\\[2pt]
\footnotesize $^{\ast}$held-out transfer-learning accuracy; the extractor was
trained on the train split, shown for reference rather than as a leakage-free CV
estimate.
\end{table}

\subsection{Quanvolutional encoding}\label{sec:quanv}
The quanvolutional front-end is the one approach with a local, convolutional
inductive bias, so it is an a priori promising candidate. On a single run it
appeared to help a comparable small CNN ($0.679$ vs.\ $0.649$). However, averaged
over $5$ seeds the picture reverses: quanv$+$CNN reaches $0.573\pm0.028$ accuracy
($F_1=0.274\pm0.224$), \emph{worse} and far more unstable than the same CNN on raw
images ($0.673\pm0.024$). The separability probe explains why
(Table~\ref{tab:sep}): the quanvolutional features score $0.527$---near the
majority-class rate and \emph{below} raw pixels ($0.699$). The fixed \emph{random}
quantum filters do not align with the discriminative signal; they wash out the
arcs rather than extracting them (in contrast to the gains on radio
galaxies~\cite{lizziobosco2024}, where the baseline was weaker). Its memoization
speedup also relies on large constant-background regions; on noisy lensing cutouts
only $\sim\!6\%$ of patches recur, so the precompute is costly here. These are
results for one configuration ($k{=}3$, $8$ filters); a sweep could shift the
(already near-chance) score.

\subsection{Quantum transfer learning}
Finally, encoding the frozen Inception CNN's features (PCA to $8$ components,
retaining $99\%$ of feature variance) and classifying them with a $240$-parameter
re-uploading VQC yields $92.7\%$ test accuracy ($F_1=0.926$, best validation
$0.964$)---statistically indistinguishable from the Inception CNN itself. The
quantum circuit reaches validation accuracy $0.95$ within the first epoch, because
the features it receives are already discriminative. This is the same circuit that
scored $0.64$ on raw-pixel PCA: the $29$-point improvement is due entirely to the
encoding. To isolate the quantum circuit's contribution, we
classify the \emph{same} $8$ PCA components with two classical baselines of
comparable or smaller size: a logistic regression ($9$ parameters) and a
$221$-parameter two-layer MLP both also reach $92.7\%$. The quantum readout head
therefore adds nothing over a trivial classical one, and this configuration is
best described as classical transfer learning with a quantum readout.

\subsection{Synthesis: separability predicts accuracy}
\begin{figure}[t]
\centering
\includegraphics[width=0.92\columnwidth]{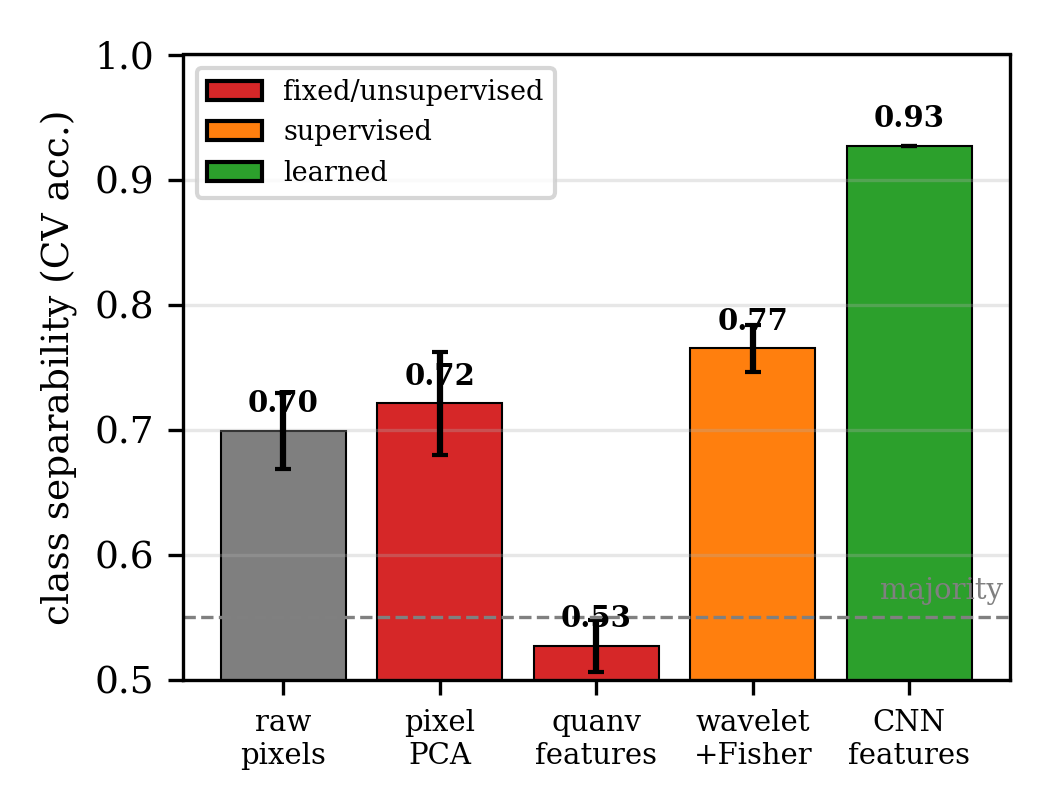}
\caption{Class separability of each encoded representation ($5$-fold CV,
RBF-SVM). Only supervised (wavelet$+$Fisher) and learned (CNN) encodings expose
discriminative structure; faithful raw-pixel encodings do not.}
\label{fig:sep}
\end{figure}

Fig.~\ref{fig:sep} arranges the encodings by separability. The ordering---quanv
($0.53$) $<$ raw pixels ($0.70$) $\approx$ pixel PCA ($0.72$) $<$ wavelet$+$Fisher
($0.77$) $<$ CNN features ($0.93$)---matches the ordering of the trained
classifiers in Table~\ref{tab:results}. In our setting the probe ordering
is thus descriptive of the trained-classifier ordering; we do not claim it is
universally predictive. Two caveats temper this synthesis. (i)~\emph{Protocol
consistency and leakage.} Table~\ref{tab:sep} mixes a $5$-fold CV probe (fit on all
$1100$ images) with a CNN-features row that is the held-out transfer accuracy
itself (hence not an independent prediction). Under a single leakage-free protocol
---SVM fit on the $770$ training images and evaluated on the $165$ test images,
with the Inception extractor trained only on the training split---the probe gives
$0.65$ (pixel PCA), $0.69$ (wavelet$+$Fisher), and $0.94$ (CNN features),
preserving the ordering; crucially the CNN-features value ($0.94$) is now genuinely
independent of the $0.927$ transfer result, resolving the circularity. (ii)~\emph{
Few points.} The rank agreement between probe and VQC accuracy is perfect in our
data (Spearman $\rho\!=\!1$), but rests on only a handful of, partly
non-independent, encodings and is therefore descriptive, not a statistical
guarantee. The predictiveness of encoded-state separability is not universal:
separability-oriented encoding design has succeeded elsewhere~\cite{triplet2025},
whereas in other domains encoded-state separability has failed to convert into
trained accuracy~\cite{vqccyber2026}. A stronger, prospective test---choosing or
tuning a new encoding by probe score and then confirming it by training (our
wavelet$+$Fisher encoding is a mild instance of this)---and a probe defined on the
quantum representation itself (e.g.\ kernel-target alignment) are left to future
work.

\section{Discussion}
The experiments give a consistent picture. \emph{The variational circuit is not
the bottleneck}: the same re-uploading ansatz yields $0.64$ on pixel PCA and $0.93$
on CNN features. \emph{Reconstruction fidelity is not the right objective}: the MPS
sweep drives fidelity to $1.0$ with no effect on accuracy. What separates a useful
encoding from a useless one is whether it exposes \emph{class-discriminative}
structure in a form a shallow circuit can read out.

This reframes quantum encoding design as a feature-engineering problem, and two
routes succeed here. (i) \emph{Supervised} selection within a structured
basis---wavelet detail coefficients chosen by Fisher score capture the localized
arcs that global, unsupervised transforms average away. (ii) \emph{Learned}
features from a CNN, which a small quantum circuit then classifies at full
accuracy. Faithful but unsupervised encodings (amplitude, MPS) and fixed random
local encodings (quanvolution) fail---even quanvolution, despite carrying the right
convolutional inductive bias, because its \emph{random} filters are not matched to
the signal.

The practical takeaway is the separability probe. It is training-free, costs seconds, correctly ranked all five encodings in our
experiments, and provides an honest classical baseline against which any claimed quantum benefit should be measured. We recommend it as a screening heuristic, rather than a guarantee, before committing to expensive VQC training.

\textbf{Limitations.} Results are for one dataset under noiseless simulation, with
$165$-image validation/test sets, so single-split metrics carry a few points of
variance (hence our cross-validated probing and multi-seed runs); we also evaluated
a single quanvolution configuration. Remaining directions---trainable encodings,
larger registers, hardware noise, and data efficiency---are deferred to the future
work below.

\section{Conclusion}
We have presented the first applications of quantum neural
networks to strong gravitational lens finding, Concretely, we assembled a reproducible
pipeline of strong classical baselines (a $92\%$ Inception CNN) and seven quantum
and hybrid models; we implemented and faithfully evaluated five image
encodings---amplitude, matrix product state, raw-pixel re-uploading, wavelet with
supervised selection, and quanvolutional integrated encoding---under a single,
fixed variational classifier and a held-out protocol; and we showed that a quantum
classifier can reach CNN-level accuracy ($92.7\%$) on real survey-like cutouts with
only a few hundred trainable quantum parameters. Along the way we established a
clear methodological message: on this task the performance of a quantum classifier
is set by its encoding's \emph{class separability}, not by encoding fidelity or
circuit expressibility, and a cheap cross-validated separability probe is, in our setting, descriptive of which encodings will
work, a useful screening heuristic rather than a universal guarantee.

\textbf{Future work.} Several directions follow naturally. (i)~\emph{Trainable and
quantum-native encodings}: end-to-end learnable feature extractors---for instance a
trainable quanvolutional front-end or a learned, shallow patch embedding---could
expose discriminative structure without a classical CNN, the central open question
this study raises. (ii)~\emph{Scaling and realism}: larger qubit registers, more
qubit-efficient loaders (Fourier- and wavelet-based state preparation), and
evaluation under hardware noise and on real survey imagery (e.g.\ \emph{Euclid} and
LSST cutouts) rather than simulations. (iii)~\emph{Data efficiency}: a controlled
test of the often-cited claim that quantum models generalize better from few labels,
which is especially relevant given how rare confirmed lenses are. (iv)~\emph{Beyond
binary detection}: extending to lens-parameter regression and to multi-class
morphological tasks. We release our code and protocols to support these follow-ups
and to serve as a baseline for quantum lens finding in the survey era.


\begin{thebibliography}{99}
\bibitem{biamonte2017} J. Biamonte \emph{et al.}, ``Quantum machine learning,''
\emph{Nature}, vol.~549, pp.~195--202, 2017.
\bibitem{schuld2019} M. Schuld and N. Killoran, ``Quantum machine learning in
feature Hilbert spaces,'' \emph{Phys.\ Rev.\ Lett.}, vol.~122, 040504, 2019.
\bibitem{plesch2011} M. Plesch and \v{C}. Brukner, ``Quantum-state preparation
with universal gate decompositions,'' \emph{Phys.\ Rev.\ A}, vol.~83, 032302,
2011.
\bibitem{schuld2021effect} M. Schuld, R. Sweke, and J.~J. Meyer, ``Effect of data
encoding on the expressive power of variational quantum-machine-learning models,''
\emph{Phys.\ Rev.\ A}, vol.~103, 032430, 2021.
\bibitem{green2025} J. Green and J. Wang, ``Quantum Encoding of Structured Data
with Matrix Product States,'' arXiv:2502.16464, 2025.
\bibitem{perezsalinas2020} A. P\'erez-Salinas \emph{et al.}, ``Data re-uploading
for a universal quantum classifier,'' \emph{Quantum}, vol.~4, p.~226, 2020.
\bibitem{henderson2020} M. Henderson \emph{et al.}, ``Quanvolutional neural
networks,'' \emph{Quantum Mach.\ Intell.}, vol.~2, no.~1, 2020.
\bibitem{lizziobosco2024} D. Lizzio Bosco, B. Portelli, and G. Serra, ``Integrated
Encoding and Quantization to Enhance Quanvolutional Neural Networks,''
arXiv:2410.05777, 2024.
\bibitem{mari2020} A. Mari \emph{et al.}, ``Transfer learning in hybrid
classical-quantum neural networks,'' \emph{Quantum}, vol.~4, p.~340, 2020.
\bibitem{sim2019} S. Sim, P.~D. Johnson, and A. Aspuru-Guzik, ``Expressibility and
entangling capability of parameterized quantum circuits,'' \emph{Adv.\ Quantum
Technol.}, vol.~2, 1900070, 2019.
\bibitem{mcclean2018} J.~R. McClean \emph{et al.}, ``Barren plateaus in quantum
neural network training landscapes,'' \emph{Nat.\ Commun.}, vol.~9, 4812, 2018.
\bibitem{bergholm2018} V. Bergholm \emph{et al.}, ``PennyLane: Automatic
differentiation of hybrid quantum-classical computations,'' arXiv:1811.04968,
2018.
\bibitem{treu2010} T. Treu, ``Strong lensing by galaxies,'' \emph{Annu.\ Rev.\
Astron.\ Astrophys.}, vol.~48, pp.~87--125, 2010.
\bibitem{schneider2006} P. Schneider, C. Kochanek, and J. Wambsganss,
\emph{Gravitational Lensing: Strong, Weak and Micro}. Springer, 2006.
\bibitem{laureijs2011} R. Laureijs \emph{et al.} (Euclid Collaboration), ``Euclid
Definition Study Report,'' arXiv:1110.3193, 2011.
\bibitem{jacobs2017} C. Jacobs, K. Glazebrook, T. Collett, A. More, and C. McCarthy,
``Finding strong lenses in CFHTLS using convolutional neural networks,''
\emph{Mon.\ Not.\ R.\ Astron.\ Soc.}, vol.~471, no.~1, pp.~167--181, 2017.
\bibitem{lanusse2018} F. Lanusse \emph{et al.}, ``CMU DeepLens: deep learning for
automatic image-based galaxy--galaxy strong lens finding,'' \emph{Mon.\ Not.\ R.\
Astron.\ Soc.}, vol.~473, no.~3, pp.~3895--3906, 2018.
\bibitem{petrillo2017} C.~E. Petrillo \emph{et al.}, ``Finding strong gravitational
lenses in the Kilo Degree Survey with convolutional neural networks,'' \emph{Mon.\
Not.\ R.\ Astron.\ Soc.}, vol.~472, no.~1, pp.~1129--1150, 2017.
\bibitem{metcalf2019} R.~B. Metcalf \emph{et al.}, ``The strong gravitational lens
finding challenge,'' \emph{Astron.\ Astrophys.}, vol.~625, A119, 2019.
\bibitem{guan2021} W. Guan \emph{et al.}, ``Quantum machine learning in high energy
physics,'' \emph{Mach.\ Learn.: Sci.\ Technol.}, vol.~2, 011003, 2021.
\bibitem{cong2019} I. Cong, S. Choi, and M.~D. Lukin, ``Quantum convolutional
neural networks,'' \emph{Nat.\ Phys.}, vol.~15, pp.~1273--1278, 2019.
\bibitem{hassanshahi2023} M. Hassanshahi \emph{et al.}, ``A quantum-enhanced
support vector machine for galaxy classification,'' \emph{RAS Techniques and
Instruments}, 2023 (arXiv:2306.00881).
\bibitem{astroqcnn} 
[Authors], ``Hybrid quantum-classical convolutional neural networks for
astrophysical object classification,'' \emph{Phys.\ Rev.\ E}, 2023.
\bibitem{triplet2025} [Authors], ``Triplet-loss-based quantum encoding for class
separability,'' arXiv:2509.15705, 2025.
\bibitem{vqccyber2026} [Authors], ``A variational quantum classifier for
cyberattack detection,'' \emph{J.\ Sens.\ Actuator Netw.}, vol.~15, no.~4, art.~67,
2026. 
\end{thebibliography}
\end{document}